\documentclass[aps,prl,reprint,twocolumn,superscriptaddress,amsmath,amssymb,floatfix]{revtex4-2}

\usepackage{graphicx}
\usepackage{bm}
\usepackage{booktabs}
\usepackage{xcolor}
\usepackage[colorlinks=true,linkcolor=blue!70!black,citecolor=blue!70!black,urlcolor=blue!70!black]{hyperref}

\newcommand{\Mpl}{M_{\mathrm{pl}}}
\newcommand{\OmGW}{\Omega_{\mathrm{GW}}}
\newcommand{\OmGWz}{\Omega_{\mathrm{GW},0}}
\newcommand{\dd}{\mathrm{d}}

\begin{document}

\title{Double-Peaked Gravitational Waves from Relativistic Inflaton Oscillons}

\author{Sai Wang}
\email{wangsai@hznu.edu.cn}
\affiliation{School of Physics, Hangzhou Normal University, No.2318 Yuhangtang Road, Yuhang District, Hangzhou 311121, China}

\author{Zhi-Chao Zhao}
\thanks{Corresponding author}
\email{zhaozc@cau.edu.cn}
\affiliation{Department of Applied Physics, College of Science, China Agricultural University, 17 Qinghua East Road, Haidian District, Beijing 100083, China}

\begin{abstract}
Infrared-localized noncanonical kinetics of top-down string origin, such as warped-throat D-brane motion, is suppressed on the slow-roll plateau, leaving cosmic microwave background (CMB) observables degenerate with canonical inflation. Yet how strongly relativistic Dirac-Born-Infeld (DBI) throat dynamics reshapes postinflationary soliton formation and gravitational-wave (GW) emission remains unresolved. Formulating the Einstein-DBI action in unconstrained Hamiltonian phase space, we resolve this regime from first principles, showing that periodic throat crossings trigger sharp sound-speed drops and fragment the condensate into compact relativistic oscillons. For a smooth monodromy potential where canonical preheating yields a single dominant GW peak, three-dimensional Fourier pseudospectral simulations reveal a robust double-peaked background whose high-to-low peak-height ratio grows approximately linearly with the throat coupling. At the strongest coupling studied, DBI dynamics enhances the GW spectral energy density at the secondary peak by a factor of nearly 30 relative to the canonical value at the same wavenumber. We further localize high-frequency GW production during oscillon formation. Overdense structures occupying only $\sim 3\%$ of the volume account for $\sim 80\%$ of the net work done on GW modes near the secondary peak. We identify two radiation bands on the GW light cone and reconstruct the double-peaked spectrum from the time-dependent anisotropic stress where a two-scale Gaussian model fails. From millihertz signals in seeded low-scale reheating to terrestrial-band oscillon-induced backgrounds, these signatures open a CMB-independent gravitational-wave avenue to probe warped-throat physics in the early Universe.
\end{abstract}
\maketitle

\emph{Introduction.}---Understanding the earliest postinflationary stages of the Universe is a central quest of fundamental physics, probing energy scales far beyond terrestrial laboratories. Precision cosmic microwave background (CMB) observations tightly constrain the slow-roll inflationary plateau through the spectral tilt, tensor-to-scalar ratio ($r_{0.05} < 0.036$)~\cite{Planck:2018jri,BICEP:2021xfz}, and equilateral non-Gaussianity ($c_s^{\mathrm{DBI}} \ge 0.086$ at $95\%$ confidence for single-field DBI inflation on CMB scales)~\cite{Alishahiha:2004eh,Chen:2006nt,Planck:2019kim}, ruling out minimally coupled monomial potentials such as $\frac{1}{2}m^2\phi^2$ while leaving the shape of the inflaton potential near its minimum poorly constrained~\cite{Lozanov:2022yoy}. Crucially, this CMB degeneracy extends to the kinetic sector. In effective field theories of inflation and top-down flux-stabilized string compactifications such as the Klebanov-Strassler warped throat~\cite{Klebanov:2000hb,Kachru:2003sx,Silverstein:2003hf,Alishahiha:2004eh,Baumann:2006cd,Bean:2007hc}, noncanonical kinetic operators localize near the infrared throat tip ($|\phi| \lesssim \mu \ll \Mpl$, with reduced Planck mass $\Mpl \equiv (8\pi G_{\mathrm{N}})^{-1/2}$). On a large-field slow-roll plateau ($|\phi| \gg \mu$) with $f(\phi)\dot{\phi}^2 \ll 1$, the warp profile decays as $f(\phi) \propto \phi^{-4}$, driving $c_s \to 1$ so that the DBI equilateral bispectrum is parametrically suppressed and infrared relativistic physics remains hidden on CMB scales.

Postinflationary preheating provides a complementary subhorizon laboratory~\cite{Kofman:1997yn,Dufaux:2007pt,Child:2013ria,Amin:2014eta,Caprini:2018mtu}. Across broad classes of CMB-viable potentials opening shallower than a quadratic mass term, including axion-monodromy, plateau, and logarithmic models~\cite{Silverstein:2008sg,McAllister:2008hb,McAllister:2014mpa,Lozanov:2022yoy}, self-resonance fragments the oscillating condensate into long-lived nontopological solitons (oscillons)~\cite{Copeland:1995fq,Amin:2010jq,Amin:2011hj,Lozanov:2017hjm} whose anisotropic dynamics radiates a stochastic gravitational-wave (GW) background~\cite{Easther:2006vd,Zhou:2013tsa,Antusch:2016con,Lozanov:2019ylm}. For canonical fields, simulations have reported double-peaked oscillon GW spectra for cuspy potentials~\cite{Liu:2017hua,Liu:2018rrt} and for smooth monodromy potentials~\cite{Hiramatsu:2020obh}. Fourier pseudospectral simulations of UV-smooth string monodromy potentials and their tested cuspy counterparts found a single dominant GW peak~\cite{Sang:2019ndv} (consistent with resolution studies of high-$k$ discretization artifacts~\cite{Amin:2018xfe}). Meanwhile, velocity-space simulations of Dirac-Born-Infeld (DBI) preheating accessed only the near-uniform warp limit ($\mu \gg |\phi|$, box-averaged $\gamma \sim \mathcal{O}(1)$) without evaluating GW emission~\cite{Sang:2020kpd}. How noncanonical DBI dynamics in the strongly relativistic regime of localized throats ($\mu \ll \Mpl$, where velocity coordinates hit $2fX \to 1^-$ square-root stiffness) reshapes soliton formation and high-frequency GW emission for a fixed smooth potential remains an open problem.

In this Letter, we resolve this strongly relativistic regime from first principles and establish double-peaked gravitational waves from relativistic oscillons as a direct, CMB-independent signature of warped-throat postinflationary dynamics. Starting from the top-down Einstein-DBI action of a warped throat in unconstrained Hamiltonian phase space, we show that once postinflationary oscillations enter a sufficiently strong throat tip, periodic sound-speed drops trigger rapid fragmentation into compact relativistic oscillons (K-oscillons~\cite{Amin:2013ika}). Three-dimensional Fourier pseudospectral simulations demonstrate that, for the same UV-smooth monodromy potential where canonical preheating yields a single dominant peak~\cite{Sang:2019ndv}, relativistic throat dynamics opens a prominent high-frequency GW channel, generating a robust secondary peak and driving the high-to-low peak ratio approximately linearly with the throat coupling from $\sim 0.05$ to $\sim 0.7$. Furthermore, by formulating a real-space band-passed tensor-work decomposition together with $(k,\nu)$ light-cone stress analysis beyond spatially averaged power spectra, we localize formation-era upper-band work inside overdense structures, resolving a bimodal light-cone radiation structure, and reconstructing the double-peaked spectrum across independent realizations where standard two-scale closures fail.

\emph{Warped-throat DBI dynamics.}---Consider single-field theories minimally coupled to gravity in signature $(-,+,+,+)$,
\begin{equation}\label{eq:action}
S = \int \dd^4x\sqrt{-g}\left[\frac{\Mpl^2}{2}R + P(X,\phi)\right],
\end{equation}
with metric determinant $g$, Ricci scalar $R$, kinetic invariant $X \equiv -\frac{1}{2}g^{\mu\nu}\partial_\mu\phi\partial_\nu\phi$, and DBI Lagrangian $P(X,\phi) = -f(\phi)^{-1}[\sqrt{1 - 2f(\phi)X} - 1] - V(\phi)$. Flattened inflationary potentials $V(\phi)$ paired with a sufficiently strong infrared-localized warp profile $f(\phi)$ generically exhibit the postinflationary mechanism studied here. Our model combines a smooth axion monodromy potential with a DBI kinetic term of top-down string origin~\cite{Silverstein:2003hf,Alishahiha:2004eh,Silverstein:2008sg,McAllister:2008hb,Sang:2019ndv,Sang:2020kpd}. For a regularized $\mathrm{AdS}_5$ throat, we take
\begin{equation}\label{eq:V_f}
V(\phi)=m^2 M^2\!\left(\!\sqrt{1+\frac{\phi^2}{M^2}}-1\right),\quad f(\phi)=\frac{\lambda}{(\phi^2+\mu^2)^2},
\end{equation}
where $m$ is the small-oscillation mass, $M \ll \Mpl$ is the potential flattening scale, $\mu \ll \Mpl$ is the infrared throat scale, and $\lambda \ge 0$ is the dimensionless warp coupling. Because preheating begins at $\bar{\phi}_0 = 0.50\Mpl$ and samples sub-Planckian excursions ($|\phi| \lesssim 0.5\Mpl$), Eq.~\eqref{eq:V_f} governs the universal infrared throat dynamics for any large-field bulk gluing~\cite{Baumann:2006cd,Bean:2007hc} or flattened-monodromy UV completion ($V \propto |\phi|^p$, $p < 1$) compatible with $r_{0.05} < 0.036$~\cite{McAllister:2014mpa,BICEP:2021xfz} matching Eq.~\eqref{eq:V_f} and the preheating initial state.

In a flat Friedmann-Lema\^{i}tre-Robertson-Walker (FLRW) spacetime $\dd s^2 = -\dd t^2 + a^2(t)(\delta_{ij} + h_{ij})\dd x^i\dd x^j$ with cosmic time $t$, scale factor $a(t)$, Hubble rate $H \equiv \dot{a}/a$, and transverse-traceless (TT) tensor perturbation $h_{ij}$, relativistic field motion drives $2f(\phi)X \to 1^-$ in velocity coordinates $(\phi,\dot{\phi})$~\cite{Sang:2020kpd}. Passing via Legendre transformation to the momentum density $\pi \equiv \partial P/\partial\dot{\phi} = \gamma\dot{\phi}$ maps the bounded velocity ball onto unconstrained phase space $(\phi,\pi,\nabla\phi)$, yielding the globally regular Lorentz factor
\begin{equation}\label{eq:gamma_ham}
\gamma(\phi,\pi,\nabla\phi) = \sqrt{\frac{1 + f(\phi)\pi^2}{1 + f(\phi)a^{-2}(\nabla\phi)^2}}.
\end{equation}
The scalar field obeys $\dot{\phi} = \pi/\gamma$ and $\dot{\pi} + 3H\pi - a^{-2}\nabla\cdot(\gamma\nabla\phi) = (\partial P/\partial\phi)_X$ with nonnegative energy density $\rho = (\pi^2 + G + f\pi^2 G)/(\sqrt{1+f\pi^2}\sqrt{1+fG} + 1) + V(\phi)$ for $G \equiv a^{-2}(\nabla\phi)^2$, preserving strict acoustic hyperbolicity and causal ($c_s \le 1$) propagation everywhere~\cite{Babichev:2007dw,Babichev:2016hys}. Sourced linear tensor modes satisfy
\begin{equation}\label{eq:gw_eom}
\ddot{h}_{ij} + 3H\dot{h}_{ij} - \frac{1}{a^2}\nabla^2 h_{ij} = \frac{2}{\Mpl^2 a^2}\left[\gamma\,\partial_i\phi\,\partial_j\phi\right]^{\mathrm{TT}},
\end{equation}
with subhorizon kinetic energy estimator $\rho_{\mathrm{GW}} = \frac{1}{4}\Mpl^2\langle\dot{h}_{ij}\dot{h}_{ij}\rangle$ and spectrum $\OmGW(k,t) \equiv \rho_c^{-1}\dd\rho_{\mathrm{GW}}/\dd\ln k$ relative to $\rho_c \equiv 3\Mpl^2 H^2$ at comoving wavenumber $k \equiv |\mathbf{k}|$~\cite{Dufaux:2007pt,Caprini:2018mtu}.

\begin{figure*}[t]
\centering
\includegraphics[width=0.98\textwidth]{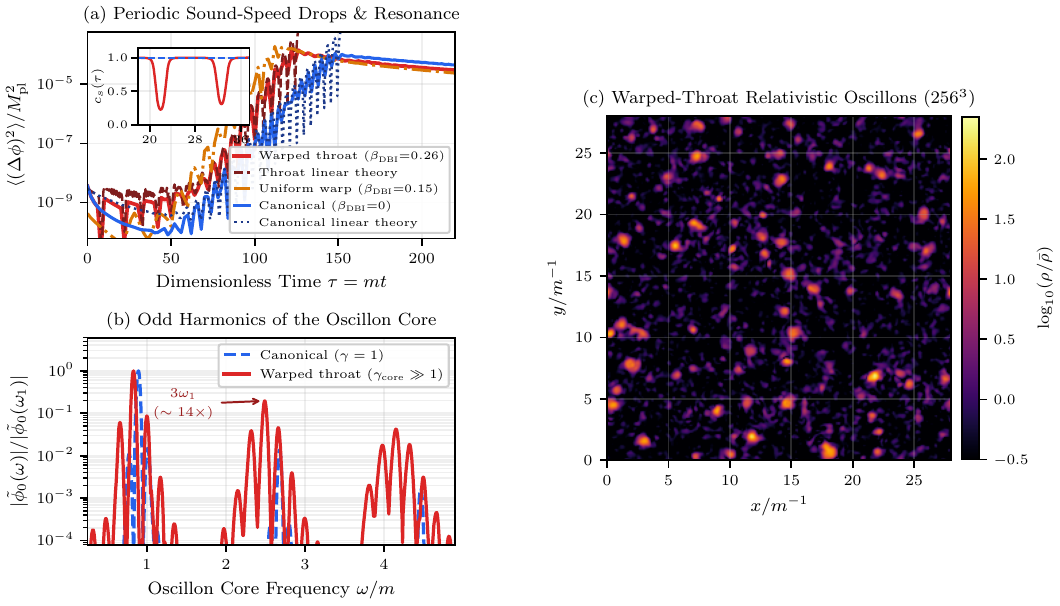}
\caption{(a)~Normalized scalar variance $\langle(\Delta\phi)^2\rangle/\Mpl^2$ versus dimensionless time $\tau = mt$ from $256^3$ pseudospectral simulations and coupled Einstein-DBI linear perturbation theory; the inset highlights periodic drops of the homogeneous sound speed $c_s(\tau) = 1/\bar{\gamma}(\tau)$ during throat crossings (solid red) versus $c_s = 1$ canonically (dashed blue). (b)~Normalized temporal Fourier spectrum $|\tilde{\phi}_0(\omega)|/|\tilde{\phi}_0(\omega_1)|$ of a spherically symmetric oscillon core ($\tau \in [180,600]$), showing $\sim 14\times$ third-harmonic amplification and breathing sidebands $n\omega_1 \pm \ell\Omega_B$ in a warped throat ($\gamma_{\mathrm{core}} \gg 1$). (c)~Midplane density contrast $\log_{10}(\rho/\bar{\rho})$ at $\tau = 220$ in a representative $256^3$ warped-throat simulation ($\beta_{\mathrm{DBI}} = 0.26$); the full three-dimensional volume hosts $\sim 2.3\times 10^3$ compact overdense structures ($\rho \ge 5\bar{\rho}$) whose high-density cores form relativistic K-oscillons ($\gamma \gg 1$).}
\label{fig:mech}
\end{figure*}

Expanding fluctuations $\Delta\phi \equiv \phi - \bar{\phi}$ in Fourier modes $\delta\phi_{\mathbf{k}}(t)$ around the oscillating condensate $\bar{\phi}(t)$, with background Lorentz factor $\bar{\gamma}(t) = [1 - f(\bar{\phi})\dot{\bar{\phi}}^2]^{-1/2}$ and sound speed $c_s(t) = 1/\bar{\gamma}(t)$~\cite{Garriga:1999vw}, yields on subhorizon scales
\begin{equation}\label{eq:mode_eom}
\delta\ddot{\phi}_{\mathbf{k}} + \left(3H + \frac{3\dot{\bar{\gamma}}}{\bar{\gamma}}\right)\delta\dot{\phi}_{\mathbf{k}} + \left[c_s^2(t)\frac{k^2}{a^2} + m_{\mathrm{eff}}^2(t)\right]\delta\phi_{\mathbf{k}} = 0,
\end{equation}
where $m_{\mathrm{eff}}^2(t) \equiv c_s^3[V''(\bar{\phi}) - (\partial^2 P_{\mathrm{kin}}/\partial\phi^2)_{\dot{\phi}} + (2a^3)^{-1}\frac{\dd}{\dd t}(a^3\bar{\gamma}^3 f'\dot{\bar{\phi}}^3)]$ and $P_{\mathrm{kin}} \equiv P + V$. Near turnarounds ($|\bar{\phi}| \gg \mu$), $c_s \approx 1$; twice every oscillation, however, $\bar{\phi}(t)$ plunges through the throat tip ($|\bar{\phi}| \lesssim \mu$), sampling the peak warp factor $f(0) = \lambda/\mu^4$ and collapsing the sound speed to $c_s \sim 0.13$ at the first crossing and $\sim 0.23, 0.31$ in the inset of Fig.~\ref{fig:mech}(a). Unlike inflationary sound-speed resonance (SSR), where oscillatory sound-speed features are externally prescribed~\cite{Cai:2018tuh}, these periodic sound-speed drops emerge dynamically from smooth throat geometry, driving nonadiabatic mode evolution in Eq.~\eqref{eq:mode_eom} and broad self-resonance across $k \sim (0.9\text{--}1.8)m$~\cite{Child:2013ria}. Coupled Newtonian-gauge evolution with metric potential $\Phi$~\cite{Mukhanov:1990me,Garriga:1999vw} confirms that for $M = 0.01\Mpl$ the amplified band lies deep inside the horizon ($aH/k \sim 10^{-2}$), shifting linear threshold-crossing times by $\lesssim 0.3\%$ [Fig.~\ref{fig:mech}(a)], in sharp contrast to Planck-scale plateau models where metric perturbations rival scalar terms during amplification~\cite{del-Corral:2026lsf,del-Corral:2025fzz}.

\emph{Relativistic oscillons.}---At fixed throat-to-potential scale ratio $\mu/M$ and initial amplitude, nonlinear condensation and internal soliton kinematics are governed by the dimensionless throat coupling,
\begin{equation}\label{eq:beta_dbi}
\beta_{\mathrm{DBI}} \equiv f(0)m^2 M^2 = \frac{\lambda m^2 M^2}{\mu^4}.
\end{equation}
Applying fourth-order multiscale envelope perturbation theory~\cite{Amin:2013ika} to Eq.~\eqref{eq:V_f} shows that throat curvature $f''(0)$ drops out at leading nonlinear order while noncanonicality strengthens attractive cubic envelope self-interactions proportionally to $(1 + \beta_{\mathrm{DBI}})$, reducing the stationary envelope amplitude required for self-trapping at fixed spatial scale. More fundamentally, the DBI square-root kinematics~\eqref{eq:gamma_ham} qualitatively transforms internal soliton dynamics relative to canonical theories. Near the core ($r \to 0$, $\nabla\phi \approx 0$), zero-crossings drive $f(0)\pi^2 \gg 1$ and $\gamma_{\mathrm{core}} \gg 1$, saturating $|\dot{\phi}|$ near the local DBI speed limit $f(0)^{-1/2}$~\cite{Silverstein:2003hf,Alishahiha:2004eh}. This speed limit deforms the core oscillation $\phi_0(t)$ from a sinusoid at $\omega_1 \lesssim m$ into a nearly triangular waveform, amplifying normalized odd harmonics ($3\omega_1$ and $5\omega_1$ by $\sim 14\times$ and $\sim 24\times$, accompanied by breathing sidebands $\Omega_B \sim 0.2\,m$) in spherical radial evolutions [Fig.~\ref{fig:mech}(b)]. Conversely, where spatial gradients exceed momentum density ($\pi^2 < G$), Eq.~\eqref{eq:gamma_ham} yields $\gamma < 1$ and lowers the turnaround ($\pi = 0$) Born-Infeld gradient energy density $(\sqrt{1 + f G} - 1)/f$ below its canonical value $\frac{1}{2}G$, whereas outside the throat ($|\phi| \gg \mu$), $f(\phi) \to 0$ suppresses noncanonical couplings relative to a uniform warp~\cite{Babichev:2016hys}. Consistently in three dimensions, warped-throat condensation produces markedly more compact oscillons than canonical preheating, with mean volume-equivalent physical radius $R_{\mathrm{eff}} \sim 3.4\,m^{-1}$ versus $\sim 4.1\,m^{-1}$ ($\sim 17\%$ smaller).

\begin{figure*}[t]
\centering
\includegraphics[width=0.98\textwidth]{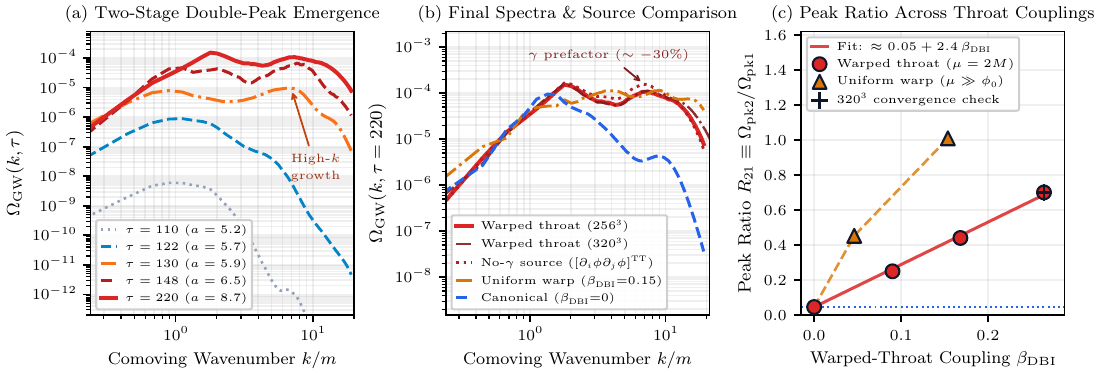}
\caption{(a)~Two-stage evolution of $\OmGW(k,\tau)$ in warped-throat DBI ($\beta_{\mathrm{DBI}} = 0.26$), where a dominant low-$k$ peak grows through the scalar-variance maximum ($\tau \simeq 122$), followed by rapid emergence of a high-$k$ secondary peak during nonlinear soliton formation ($\tau \in [122,148]$) and continued growth to $\tau = 220$. (b)~Spectra at $\tau = 220$ comparing warped-throat DBI on $256^3$ and $320^3$ grids, an auxiliary evolution omitting $\gamma$ from the tensor source ($[\partial_i\phi\partial_j\phi]^{\mathrm{TT}}$, relative to which the full DBI source lowers the upper maximum by $\sim 30\%$), uniform-warp DBI ($\beta_{\mathrm{DBI}} = 0.15$), and single-dominant-peak canonical monodromy ($\beta_{\mathrm{DBI}} = 0$). (c)~Approximate linear scaling of the high-to-low-band peak ratio $R_{21} \equiv \Omega_{\mathrm{pk2}}/\Omega_{\mathrm{pk1}}$ ($5.5 \le k/m \le 15.5$ vs.\ $k/m < 5.5$) with throat coupling $\beta_{\mathrm{DBI}}$ along the warped-throat family ($\mu = 2M$), separated from the broader-spectrum uniform-warp branch ($\mu \gg \phi_0$).}
\label{fig:spec}
\end{figure*}

\emph{Double-peaked gravitational waves and source mechanism.}---We evolve the three-dimensional scalar Hamiltonian system and Eq.~\eqref{eq:gw_eom} self-consistently with FLRW expansion sourced by the spatial-mean energy density using a Fourier pseudospectral solver (cross-checked in \texttt{CosmoLattice}~\cite{Figueroa:2020rrl,Figueroa:2021yhd}) on $256^3$ and $320^3$ periodic lattices ($L = 28\,m^{-1}$) up to $\tau \equiv mt = 220$, initialized from leading-order DBI adiabatic vacuum fluctuations~\cite{Garriga:1999vw} at $\bar{\phi}_0 = 0.50\Mpl$ ($m = 3.1\times 10^{-5}\Mpl$, $M = 0.01\Mpl$~\cite{Sang:2020kpd}). At fixed smooth potential $V(\phi)$, we simulate canonical preheating ($\beta_{\mathrm{DBI}} = 0$), a controlled warped-throat family ($\mu = 2M = 0.02\Mpl$) at $\beta_{\mathrm{DBI}} = 0.09, 0.17, 0.26$ ($\lambda = 1.5\times 10^5, 2.8\times 10^5, 4.4\times 10^5$, all starting with $\gamma_0 - 1 \lesssim 10^{-5}$), and uniform-warp benchmarks ($\mu = 5\times 10^3\Mpl$) at $\beta_{\mathrm{DBI}} = 0.05, 0.15$ ($\lambda = 3\times 10^{26}, 10^{27}$). Static weak-field Poisson reconstruction at $\tau = 220$ confirms small metric potentials across all runs ($|\Phi| \lesssim 10^{-2}$), shifting $H^2$~\cite{Buchert:1999er,del-Corral:2026lsf} by $\lesssim 0.1\%$ and yielding a reconstructed metric-gradient TT auto-power below $5\times 10^{-6}$ of the scalar TT source~\cite{del-Corral:2025fzz}.

Warped-throat self-resonance advances the variance-peak fragmentation time $\tau_{\mathrm{frag}}$ from $\sim 148$ canonically to $\sim 122$ at $\beta_{\mathrm{DBI}} = 0.26$ (Table~\ref{tab:summary}), with the GW energy fraction near $\tau \sim 100$ already $\sim 10^3$ times larger while $\OmGW(k,\tau)$ remains dominated by a single low-$k$ peak through $\tau \simeq 122$ [Fig.~\ref{fig:spec}(a)]. Identifying oscillon candidates as periodic face-connected overdense regions with $\rho \ge 5\bar{\rho}$ and comoving volume $\ge 0.08\,m^{-3}$ (defining the soliton energy fraction $f_{\mathrm{osc}}$), the uniform-warp benchmark ($\beta_{\mathrm{DBI}} = 0.15$) develops strong short-wavelength gradients and contains $f_{\mathrm{osc}} \sim 35\%$ at $\tau = 220$ (versus $\sim 60\%$ canonically), whereas warped-throat dynamics ($\beta_{\mathrm{DBI}} = 0.26$) concentrates $f_{\mathrm{osc}} \sim 45\%\text{--}50\%$ across $\sim 2.3\times 10^3$ compact overdense structures hosting relativistic K-oscillons [$n_{\mathrm{osc}} \sim 0.10\,m^3$, with high-density cores reaching $\rho/\bar{\rho} \gtrsim 170$ and interior Lorentz factors $\gamma_{99.9} \sim 8.4$, $\gamma_{\max} \sim 15\text{--}22$ at $\tau = 220$, and $\gtrsim 30$ during initial collapse; Fig.~\ref{fig:mech}(c)].

\begin{table}[b]
\caption{Summary of representative $256^3$ pseudospectral simulations ($L = 28\,m^{-1}$, $\tau = 220$; the $320^3$ run initializes vacuum modes on the finer grid) across canonical monodromy, warped throats ($\mu = 2M$), and uniform warps ($\mu \gg \bar{\phi}_0$), listing throat coupling $\beta_{\mathrm{DBI}}$, variance-peak time $\tau_{\mathrm{frag}}$, oscillon-catalog Lorentz quantiles $\gamma_{99.9}$ ($\gamma_{\max}$), soliton energy fraction $f_{\mathrm{osc}}$, primary peak $\Omega_{\mathrm{pk1}}$ ($k_1/m$), and high-to-low peak ratio $R_{21}$.}
\label{tab:summary}
\begin{ruledtabular}
\begin{tabular}{lcccccc}
Regime & $\beta_{\mathrm{DBI}}$ & $\tau_{\mathrm{frag}}$ & $\gamma_{99.9}\,(\gamma_{\max})$ & $f_{\mathrm{osc}}$ & $10^4\Omega_{\mathrm{pk1}}\,(k_1)$ & $R_{21}$ \\
\colrule
Canon. & $0$ & $148$ & $1.0\,(1.0)$ & $60.3\%$ & $0.95\,(1.35)$ & $0.05$ \\
Throat & $0.09$ & $140$ & $3.2\,(6.1)$ & $60.2\%$ & $1.45\,(1.57)$ & $0.25$ \\
Throat & $0.17$ & $128$ & $5.3\,(13.8)$ & $55.8\%$ & $1.67\,(1.80)$ & $0.44$ \\
Throat & $0.26$ & $122$ & $8.3\,(16.5)$ & $50.4\%$ & $1.54\,(1.80)$ & $0.70$ \\
$320^3$ & $0.26$ & $122$ & $8.4\,(15.5)$ & $45.1\%$ & $1.62\,(1.80)$ & $0.70$ \\
Unif. & $0.05$ & $136$ & $3.1\,(6.7)$ & $53.6\%$ & $1.45\,(2.69)$ & $0.45$ \\
Unif. & $0.15$ & $112$ & $4.1\,(6.9)$ & $35.0\%$ & $1.14\,(3.81)$ & $1.01$ \\
\end{tabular}
\end{ruledtabular}
\end{table}

Crucially, whereas pseudospectral evolution of canonical smooth monodromy yields a single dominant peak ($R_{21} \equiv \Omega_{\mathrm{pk2}}/\Omega_{\mathrm{pk1}} \sim 0.05$)~\cite{Sang:2019ndv}, relativistic warped-throat dynamics ($\beta_{\mathrm{DBI}} = 0.26$) triggers an explosive $\sim 2.5\times 10^3$ high-$k$ surge across $122 \lesssim \tau \lesssim 130$, generating a prominent secondary peak near $k_2 \sim (7.2\text{--}7.6)m$ with $\OmGW(k_2) \sim 1.1\times 10^{-4}$ at $\tau = 220$, nearly $30\times$ the canonical value at $k_2$. In Eq.~\eqref{eq:gw_eom}, the $\gamma$ prefactor modulates both interior ($\gamma \ge 1$) phase interference and gradient ($\gamma < 1$) stresses, lowering this upper maximum by $\sim 30\%$ relative to an auxiliary source $[\partial_i\phi\partial_j\phi]^{\mathrm{TT}}$ [Fig.~\ref{fig:spec}(b); Supplemental Material]. Along the warped-throat sequence, $R_{21}$ grows approximately linearly with the throat coupling,
\begin{equation}\label{eq:r21_law}
R_{21}^{\mathrm{throat}}(\beta_{\mathrm{DBI}}) \approx 0.05 + 2.4\,\beta_{\mathrm{DBI}}.
\end{equation}
At $\beta_{\mathrm{DBI}}=0.26$, the upper peak persists across independent $256^3$ realizations and $320^3$ grid refinements, with $R_{21}\simeq 0.68\text{--}0.74$ (linear extrapolation from $\beta_{\mathrm{DBI}} \le 0.17$ gives $\sim 0.66$). The warped-throat sequence remains cleanly separated from the broader-spectrum uniform-warp branch [Fig.~\ref{fig:spec}(c)].

\begin{figure*}[t]
\centering
\includegraphics[width=0.98\textwidth]{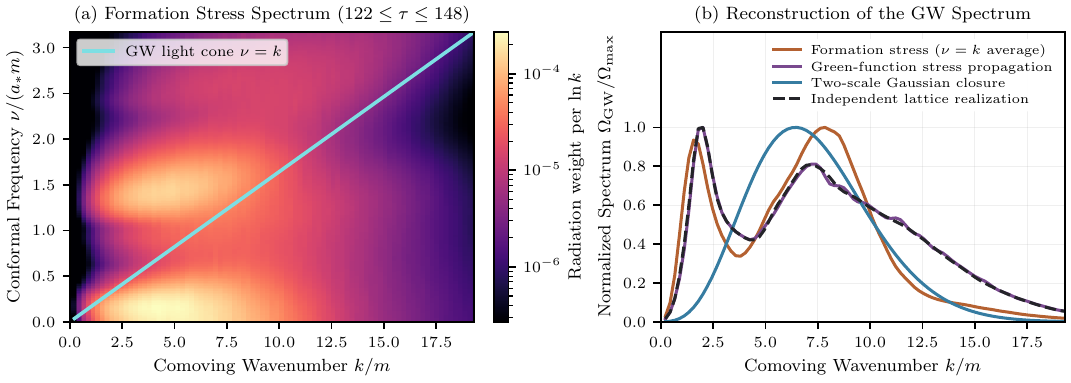}
\caption{Spatiotemporal light-cone stress spectrum during relativistic oscillon formation ($\beta_{\mathrm{DBI}} = 0.26$) and cross-realization spectral reconstruction. (a)~Full-box wavenumber-frequency TT stress radiation power weighted by $k^3$ across $122 \le \tau \le 148$ [$a_* \equiv a(\tau{=}135)$]; the subhorizon GW light cone $\nu = k$ intersects two distinct spatiotemporal radiation bands. (b)~Peak-normalized spectra at $\tau = 220$, comparing the phase-averaged formation light-cone profile, Green-function propagation of one realization's recorded TT stress ($0 \le \tau \le 220$, retaining all unequal-time phase correlations), a two-scale Gaussian closure over $0 \le \tau \le 220$ (one correlation length and one coherence time per window), and the lattice spectrum of an independent realization.}
\label{fig:stressforecast}
\end{figure*}

To identify the physical origin of this high-frequency channel directly in three dimensions beyond spatially averaged power spectra, we evaluate the band-passed local tensor-work density $J_B(\mathbf{x},t) = \frac{1}{2}\dot{h}_{B,ij}^{\mathrm{TT}}\gamma\partial_i\phi\partial_j\phi / a^2$ in real space [where $\dot{h}_{B,ij}^{\mathrm{TT}}(\mathbf{x},t)$ is the inverse Fourier transform of $\dot{h}_{ij}^{\mathrm{TT}}(\mathbf{k},t)$ band-pass filtered to $k \in B$] together with the full-box $(k,\nu)$ stress spectrum along the GW light cone across $\sim 4.1\times 10^4$ wavevectors up to $k/m \simeq 19.3$ (Supplemental Material). Across the secondary-peak band $B_2$ ($6.8 \lesssim k/m \lesssim 8.0$), the redshift-weighted net work rate $a^4\langle J_{B_2}\rangle$ peaks sharply during soliton formation near $\tau \sim 133$ ($\sim 42\%\text{--}44\%$ of cumulative work $\int a^4\langle J_{B_2}\rangle\,\dd t$ through $\tau = 220$ injected across $122 \le \tau \le 148$ and $\sim 39\%\text{--}42\%$ across $165 \le \tau \le 220$), with $\sim 83\%\text{--}84\%$ of formation-era signed $B_2$ work concentrated inside overdense structures ($\rho \ge 5\bar{\rho}$, occupying $\sim 3.5\%$ of the volume, versus $\sim 4\%$ under random mask translations; Supplemental Material, Fig.~\ref{fig:sourcework}). Independently, in wavenumber-conformal-frequency space $(k,\nu)$ [Fig.~\ref{fig:stressforecast}(a)], the full-box formation-window TT stress populates a second, broadband high-frequency radiation band intersected by the GW light cone $\nu = k$ near $k \sim (7\text{--}8)m$ ($k_2/a \sim 1.2\,m$ at peak injection). Because an isolated spherical core has zero TT projection ($2\omega_1 \simeq 1.66\,m$ accounts for $\lesssim 5\%$ of signed $B_2$ work) and standard two-scale Gaussian closures collapse the bimodal source into a single broad lobe [Fig.~\ref{fig:stressforecast}(b)], retaining the mode-resolved light-cone structure is essential. Green-function propagation of one realization's recorded TT stress over $0 \le \tau \le 220$ predicts the upper peak at $(k_2, \Delta k_2)/m \simeq (7.4, 3.7)$, matching $\simeq (7.2, 3.9\text{--}4.0)$ across independent lattice realizations within angular-sampling scatter. In both realizations with recorded TT stress, propagating only the formation-window stress ($122 \le \tau \le 148$) already yields a broad upper band at $k_2/m \simeq 7.6\text{--}7.9$ with $\Delta k_2 \simeq 4\,m$ above the inter-peak valley. Later emission and interference between epochs shape the final profile (Supplemental Material).

\begin{figure*}[t]
\centering
\includegraphics[width=0.98\textwidth]{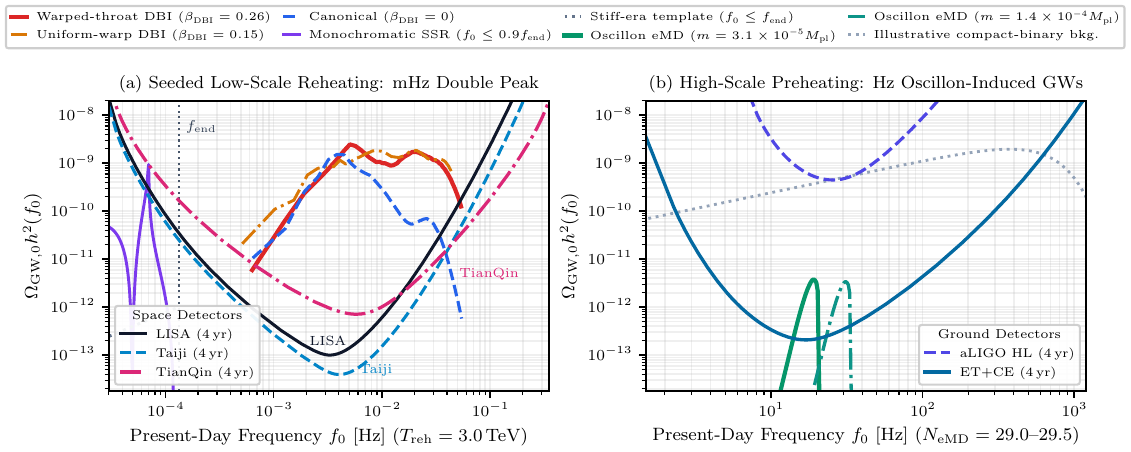}
\caption{Present-day GW signatures $\OmGWz h^2(f_0)$ against power-law-integrated sensitivity curves~\cite{Thrane:2013oya}. (a)~Space-band mHz double-peak spectra for seeded low-scale prompt reheating at $T_{\mathrm{reh}} = 3.0\,\mathrm{TeV}$ (for inhomogeneous seeds reproducing the simulated nonlinear spectrum), comparing warped-throat DBI ($\beta_{\mathrm{DBI}} = 0.26$), uniform-warp DBI ($\beta_{\mathrm{DBI}} = 0.15$), canonical monodromy ($\beta_{\mathrm{DBI}} = 0$), monochromatic inflationary SSR ($2k_* = 0.90 k_{\mathrm{end}}$)~\cite{Cai:2018tuh,Kohri:2018awv}, and horizon-truncated stiff-era ($k \le k_{\mathrm{end}}$)~\cite{Giovannini:1998bp,Figueroa:2019paj} spectra [$k_{\mathrm{end}} \equiv (aH)_{\epsilon_H=1}$, $f_{\mathrm{end}} = k_{\mathrm{end}}/(2\pi a_0)$] against 4-yr LISA~\cite{Robson:2018ifk}, Taiji~\cite{Ruan:2018tsw}, and TianQin~\cite{TianQin:2015yph,Liang:2021bde}. (b)~Terrestrial-band oscillon-induced GWs for high-scale inflaton masses ($m = 3.1\times 10^{-5}\Mpl$~\cite{Sang:2020kpd} and $1.4\times 10^{-4}\Mpl$, assuming a CMB-compatible plateau completion~\cite{McAllister:2014mpa}) after $N_{\mathrm{eMD}} = 29.0$ and $29.5$ e-folds of K-oscillon matter domination (compensated large-scale Poisson isocurvature fluctuations with $n_{\mathrm{osc}} \simeq 0.102\,m^3$, sudden decay), compared with 4-yr sensitivities computed from the noise spectra of Refs.~\cite{Schmitz:2020syl,Schmitz:2020data} for the aLIGO Hanford--Livingston pair (SNR threshold $2$)~\cite{LIGOScientific:2014pky} and combined ET+CE (threshold $10$)~\cite{Punturo:2010zz,Hild:2010id,Reitze:2019iox}, and with an illustrative compact-binary background ($\propto f_0^{2/3}$ in inspiral with high-frequency rolloff)~\cite{KAGRA:2021kbb}.}
\label{fig:obs}
\end{figure*}

\emph{Observational signatures.}---Warped-throat relativistic oscillon dynamics opens two complementary observational avenues across gravitational-wave frequency bands, depending on the energy scale and reheating history. First, under prompt thermalization into radiation ($\Gamma_{\mathrm{reh}} \gtrsim H_{220} \equiv H(\tau{=}220)$, $3\Mpl^2 H_{220}^2 = (\pi^2/30)g_* T_{\mathrm{reh}}^4$~\cite{Dufaux:2007pt,Caprini:2018mtu,Planck:2018vyg}), redshifting a dimensionless emission template preserves $(k_2/k_1 \sim 4, R_{21})$ with $\OmGWz h^2 \simeq 1.6\times 10^{-5}(106.75/g_*)^{1/3}\OmGW$~\cite{Easther:2006vd}. High-scale inflaton masses [$m \sim (0.3\text{--}1.4)\times 10^{-4}\Mpl$] place the direct peaks near $f_0 \sim 10^9\,\mathrm{Hz}$~\cite{Sang:2019ndv}. For our mHz benchmark, the maximum adiabatic vacuum variance through $\tau=220$ is only $\sim 3\times10^{-37}$ of the variance measured at fragmentation on the lattice (Supplemental Material). Producing the double peak in this band thus requires additional seeding. In low-scale hybrid, waterfall, or warped-throat modulus scenarios where classical or tachyonic seeds reproduce the simulated nonlinear spectrum, $T_{\mathrm{reh}} \sim 3\,\mathrm{TeV}$ gives
\begin{equation}\label{eq:f12}
f_{1,2} \sim \{5,\, 21\}\,\mathrm{mHz}\left(\frac{T_{\mathrm{reh}}}{3\,\mathrm{TeV}}\right),
\end{equation}
with $h^2\OmGWz \sim \{2.5, 1.7\}\times 10^{-9}$ cleanly above the cutoffs of monochromatic SSR ($0.90 f_{\mathrm{end}}$) and horizon-bounded stiff-era ($f_{\mathrm{end}}$) backgrounds, placing both peaks squarely within reach of LISA, Taiji, and TianQin to probe $(T_{\mathrm{reh}}, \beta_{\mathrm{DBI}})$ [Fig.~\ref{fig:obs}(a)].

Second, at high-scale inflaton masses ($m = 3.1\times 10^{-5}\Mpl$~\cite{Sang:2020kpd} and $1.4\times 10^{-4}\Mpl$, embedded in a CMB-compatible large-field plateau completion~\cite{McAllister:2014mpa}), weak couplings to daughter fields ($\Gamma_{\mathrm{reh}} \ll H_{220}$, natural for Yukawa couplings $\lesssim 10^{-4}$~\cite{Lozanov:2022yoy}) allow the pressureless relativistic-oscillon ensemble ($f_{\mathrm{osc}} \sim 0.5$) to drive an early matter-dominated (eMD) era of $N_{\mathrm{eMD}} \equiv \ln(a_{\mathrm{dec}}/a_{220})$ e-folds~\cite{Amin:2011hj,Lozanov:2017hjm}, consistent with isolated flat-space radial K-oscillons retaining $\sim 50\%$ of their initial energy inside $r \simeq 12\,m^{-1}$ at $\tau = 3000$. Upon a rapid transition to radiation, initially compensated large-scale Poissonian number-density fluctuations ($n_{\mathrm{osc}} \sim 0.10\,m^3$, yielding $\mathcal{P}_{\Phi_{\mathrm{MD}}} \simeq \frac{1}{25}\mathcal{P}_{\delta_n}$ once ambient radiation redshifts away~\cite{Papanikolaou:2020qtd,Lozanov:2026dgu}) excite scalar acoustic oscillations whose mode pairs resonantly source second-order GWs~\cite{Inomata:2019ivs,Papanikolaou:2020qtd,Domenech:2020ssp,Lozanov:2022yoy,Lozanov:2026dgu}. For representative durations $N_{\mathrm{eMD}} = 29.0$ and $29.5$ ($T_{\mathrm{dec}} \sim 0.15\text{--}0.22\,\mathrm{PeV}$) and linear source cutoff $\mathcal{P}_\delta(k_{\mathrm{nl}}) = 1$, the oscillon-induced GW background peaks in the terrestrial band at $f_{\mathrm{peak}} \sim 19\text{--}31\,\mathrm{Hz}$ with $h^2\OmGWz \sim (3.4\text{--}3.8)\times 10^{-12}$ ($\sim 4\times 10^{-13}$ at $\mathcal{P}_\delta = 0.3$), reaching 4-yr combined ET+CE instrument-noise signal-to-noise ratios of $\sim 30\text{--}72$ ($\sim 4.5\text{--}8.2$ at $\mathcal{P}_\delta = 0.3$, below the adopted threshold of $10$) [Fig.~\ref{fig:obs}(b)].

\emph{Conclusions.}---Infrared-localized noncanonical kinetics, arising in top-down string compactifications yet hidden on the slow-roll CMB plateau, awakens dramatically after inflation. Periodic throat crossings drive sharp sound-speed drops and fragment the inflaton condensate into compact relativistic oscillons, strongly amplifying high-frequency tensor emission into a robust double-peaked GW background from a UV-smooth potential. Beyond resolving strongly relativistic warped-throat preheating in unconstrained Hamiltonian phase space, combining real-space band-passed tensor-work decomposition with $(k,\nu)$ light-cone stress analysis establishes a general framework for resolving nonlinear cosmological GW sources where standard two-scale closures fail. Across seeded low-scale reheating in the mHz band and high-scale oscillon matter domination in the terrestrial Hz band, these signatures open a CMB-independent gravitational-wave avenue to probe relativistic warped-throat string dynamics in the early Universe.

\vspace{5mm}
\acknowledgments

We appreciate Yu Sang and Chi Tian for helpful discussion. 
S.W. is supported by the National Natural Science Foundation of China (Grant Nos. 12675065, 12533001, 12175243). 
Z.C.Z. is supported by the National Key Research and Development Program of China (Grant No. 2021YFC2203001). 
This study was supported by the Advanced Computation Center of Hangzhou Normal University and the High-performance Computing Platform of China Agricultural University.

\bibliographystyle{apsrev4-2}
\bibliography{DBI_Oscillon_PRL}

\clearpage
\onecolumngrid
\begin{center}
\textbf{\large SUPPLEMENTAL MATERIAL\\``Double-Peaked Gravitational Waves from Relativistic Inflaton Oscillons''}
\end{center}
\vspace{0.6em}

\setcounter{equation}{0}
\setcounter{figure}{0}
\setcounter{table}{0}
\renewcommand{\theequation}{S\arabic{equation}}
\renewcommand{\thefigure}{S\arabic{figure}}
\renewcommand{\thetable}{S\arabic{table}}
\renewcommand{\theHequation}{S\arabic{equation}}
\renewcommand{\theHfigure}{S\arabic{figure}}

In this Supplemental Material, we detail (I)~the exact discrete tensor energy budget, oscillon-candidate catalog criteria, real-space signed tensor-work decomposition, spatial decomposition of the $\gamma$-prefactor effect, core-harmonic fitting, and lattice convergence tests, (II)~cross-realization light-cone stress propagation, two-scale correlation closures, and peak-width definitions, and (III)~adiabatic vacuum scaling for seeded low-scale scenarios together with longevity, linear-cutoff, and instrument-noise SNR benchmarks for oscillon-induced gravitational waves.

\emph{I. Real-Space Tensor-Work Decomposition, Harmonic Tests, and Lattice Convergence.}---For any comoving wavenumber band $B$, let $h_{B,ij}^{\mathrm{TT}}(\mathbf{x},t)$ and $\dot{h}_{B,ij}^{\mathrm{TT}}(\mathbf{x},t)$ denote the real-space tensor fields obtained by retaining only Fourier modes $|\mathbf{k}| \in B$ prior to inverse Fourier transformation. Writing band kinetic density $K_B \equiv \frac{1}{8}\Mpl^2\langle\dot{h}_{B,ij}^{\mathrm{TT}}\dot{h}_{B,ij}^{\mathrm{TT}}\rangle$, gradient density $G_B \equiv \frac{1}{8}\Mpl^2 a^{-2}\langle\partial_l h_{B,ij}^{\mathrm{TT}}\partial_l h_{B,ij}^{\mathrm{TT}}\rangle$, and DBI gradient stress $\Pi_{ij} \equiv a^{-2}\gamma\,\partial_i\phi\,\partial_j\phi$, contracting the FLRW tensor wave equation with $\dot{h}_{B,ij}^{\mathrm{TT}}$ yields the exact band-passed energy identity
\begin{equation}\label{eq:sm_work}
\frac{\dd}{\dd t}\!\left[a^4(K_B + G_B)\right] = a^4\!\left[\langle J_B\rangle + 2H(G_B - K_B)\right], \qquad J_B(\mathbf{x},t) \equiv \frac{1}{2}\dot{h}_{B,ij}^{\mathrm{TT}}(\mathbf{x},t)\,\Pi_{ij}(\mathbf{x},t),
\end{equation}
which closes across the Crank-Nicolson tensor integrator to a cumulative residual below $2.3\times 10^{-10}$ ($4.0\times 10^{-10}$ single-step) relative to the peak recorded $a^4(K_B + G_B)$. Across the secondary-peak wavenumber band $B_2 \equiv \{k : 6.84 < k/m < 7.97\}$ centered on $k_2 = 7.41\,m$, the cumulative redshift-weighted net work $W_{B_2}(\tau) \equiv \int_0^{\tau/m} a^4(t)\langle J_{B_2}(t)\rangle\,\dd t$ (with $\tau \equiv mt$) through $\tau = 220$ receives $6.6\%$ from $122 \le \tau \le 130$, $35.8\%$ from $130 \le \tau \le 148$ ($42.4\%$ across the formation burst $122 \le \tau \le 148$, with injection rate $a^4\langle J_{B_2}\rangle$ peaking at $\tau = 132.75$ and $132.65$ in two independent realizations), $16.2\%$ from $148 \le \tau \le 165$, and $41.4\%$ ($42.1\%$ in the second realization, whose unsmoothed upper maximum shifts one wavenumber shell from $7.405\,m$ to $7.181\,m$, $R_{21} = 0.700$ vs.\ $0.675$) across $165 \le \tau \le 220$ [Fig.~\ref{fig:sourcework}(a)]. Three-dimensional oscillon-candidate catalogs and $f_{\mathrm{osc}}$ select periodic face-connected overdense regions satisfying $\rho \ge 5\bar{\rho}$ and containing at least $\max(4,\lceil 0.08/(m\Delta x)^3\rceil)$ cells ($62$ cells on $256^3$). Constructing Gaussian-smoothed ($\sigma = 1$ reference grid cell) indicator masks $W(\mathbf{x},t)$ for connected overdense structures during $122 \le \tau \le 148$ and evaluating the periodic-translation functional $F(\mathbf{d}) \equiv \int\dd t\,a^4\langle W(\mathbf{x}+\mathbf{d},t)J_{B_2}(\mathbf{x},t)\rangle / \int\dd t\,a^4\langle J_{B_2}\rangle$ over all $N^3$ lattice shifts $\mathbf{d}$ shows that $\rho \ge 5\bar{\rho}$ regions ($3.5\%$ of volume) supply $83.0\%$ ($83.2\%$ in the second realization; spanning $94\%$ to $64\%$ across $3\bar{\rho}$ to $8\bar{\rho}$) of signed work, compared with a translation mean of $4.1\%$ [central $95\%$ interval $3.1\%\text{--}5.2\%$; Fig.~\ref{fig:sourcework}(b)]. Because $J_{B_2}$ contracts local stress with the full band-passed tensor velocity, $F(\mathbf{0})$ quantifies signed work including inter-region phase interference rather than standalone positive-definite emission from an isolated region.

\begin{figure}[htbp]
\centering
\includegraphics[width=0.96\textwidth]{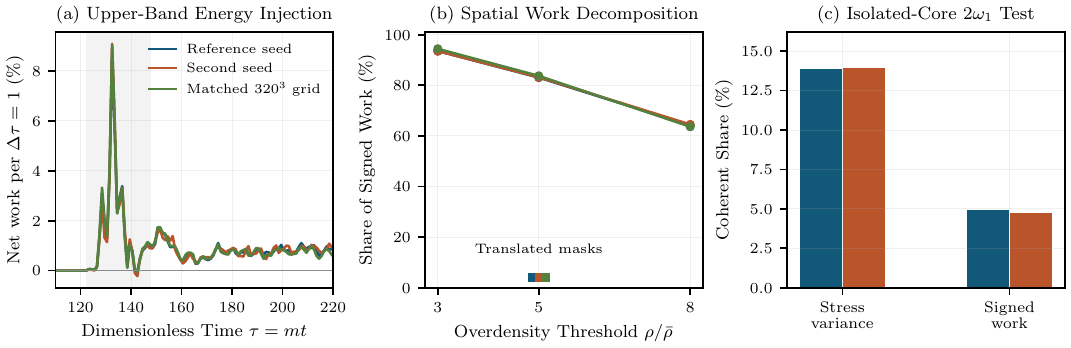}
\caption{Spatially and temporally resolved tensor-work decomposition in the secondary-peak wavenumber band $B_2$ ($6.84 < k/m < 7.97$) at $\beta_{\mathrm{DBI}} = 0.26$. (a)~Redshift-weighted net work rate per unit $\tau = mt$ relative to cumulative band work $W_{B_2}(220)$ through $\tau = 220$ (shading marks the formation burst $122 \le \tau \le 148$). (b)~Fraction of formation-window signed work localized within overdense structures ($\rho/\bar{\rho} \ge 3, 5, 8$); squares denote the median and central $95\%$ range under periodic mask translations at $\rho \ge 5\bar{\rho}$. (c)~Fraction of $B_2$ stress variance and signed tensor work explained by fitting a coherent sinusoid at the doubled radial-core frequency $2\omega_1$ independently to every mode and polarization.}
\label{fig:sourcework}
\end{figure}

In the reference $256^3$ realization (with a comparable $-27.5\%$ reduction in a separate $96^3$, $L=10.5\,m^{-1}$ control run), decomposing the $-30.7\%$ upper-peak reduction between the full DBI source and the no-$\gamma$ auxiliary source $[\partial_i\phi\partial_j\phi]^{\mathrm{TT}}$ [Fig.~\ref{fig:spec}(b)] at $k_2 = 7.41\,m$ separates $28.4$ percentage points of same-wavenumber suppression from $2.3$ percentage points due to the no-$\gamma$ crest lying at $6.73\,m$. Partitioning space instantaneously around each lump's density maximum and volume-equivalent radius $R_{\mathrm{eff}}$ via the exact bilinear decomposition $\Omega_{\mathrm{no}\text{-}\gamma} - \Omega_{\mathrm{DBI}} \propto \sum_A \operatorname{Re}\langle (\dot{h}_{\mathrm{no}\text{-}\gamma} + \dot{h}_{\mathrm{DBI}})^* \Delta\dot{h}_A\rangle$ [where $\Delta\dot{h}_A$ is the terminal response sourced by $(1-\gamma)\partial_i\phi\partial_j\phi$ within region $A$] assigns $16.0$ percentage points ($56\%$ of the same-wavenumber reduction) to lump interiors ($r < 0.8 R_{\mathrm{eff}}$), $7.5$ percentage points to transition layers ($0.8 \le r/R_{\mathrm{eff}} \le 1.2$), and $5.0$ percentage points to ambient space; partitioned instead by local Lorentz factor, the same $28.4$-point suppression combines $12.5$ percentage points from $\gamma < 1$ gradient suppression with $16.0$ percentage points of net destructive interference from $\gamma \ge 1$ regions. Fitting a coherent oscillation at the late spherical-core doubled frequency $2\omega_1 = 1.66\,m$ (allowing independent amplitudes and phases for every wavevector and polarization across $B_2$ during $122 \le \tau \le 148$) explains $13.8\%$ and $13.9\%$ of the stress variance across the two $256^3$ realizations and accounts for only $4.9\%$ and $4.7\%$ of the signed tensor work [Fig.~\ref{fig:sourcework}(c); $4.95\%$ when the time step is halved, which preserves the dense-region work share at $83.01\%$, yields $R_{21}=0.6998$ at $\tau=220$, and shifts cumulative band work by $+1.1\%$]. The upper peak persists under grid refinement~\cite{Amin:2018xfe}, with $R_{21}\simeq 0.7$ on both the $256^3$ and $320^3$ grids (Table~\ref{tab:summary}). With matched initial modes, overdense regions still supply $\simeq 84\%$ of the formation-era $B_2$ work on $320^3$. The scalar continuity residual at $\tau=220$ falls from $6.4\%\text{--}6.5\%$ on $256^3$ to $0.98\%$ on the matched $320^3$ grid (recorded snapshots and $\tau=148$ interpolations remain below $0.83\%$ across $\tau \le 148$ in both standard-step $256^3$ realizations and matched $320^3$). Long-time continuations to $\tau=400$ verify that tracking late emission requires resolving short-scale scalar gradients. Whereas coarse evolutions reach maximum continuity residuals of $141\%$ ($256^3$), $49\%$ ($256^3$ half-step), and $77\%$ ($96^3$, $L=10.5\,m^{-1}$), refining the $L=10.5\,m^{-1}$ box to $160^3$ keeps the recorded residual within $6.2\%$ through $\tau=400$, adding $32.5\%$ of $W_{B_2}(220)$ after $\tau=220$ before tapering to $0.75\%$ of $W_{B_2}(400)$ [$1.0\%$ of $W_{B_2}(220)$] over $390 \le \tau \le 400$.

\emph{II. Cross-Realization Light-Cone Stress Propagation and Correlation Closures.}---In a reference $256^3$ simulation ($\beta_{\mathrm{DBI}} = 0.26$), we recorded both TT source polarizations $S_\lambda(\mathbf{k},t) \equiv 2\Mpl^{-2}\Pi_\lambda^{\mathrm{TT}}(\mathbf{k},t)$ at every time step across $41,212$ nonconjugate wavevectors sampling all $86$ wavenumber shells from the fundamental mode up to shell center $k/m = 19.30$ (up to $512$ random directions per shell), without preselecting a search window around the upper peak. Propagating an interval source $[t_1,t_2]$ (from zero initial tensor state at $t_1$, with forcing switched off after $t_2$) via the retarded FLRW tensor Green function $G_k(t,t')$,
\begin{equation}\label{eq:sm_green}
\dot{h}_\lambda(\mathbf{k},t) = \int_{t_1}^{t_2}\dd t'\,\partial_t G_k(t,t')\,S_\lambda(\mathbf{k},t') \qquad (t \ge t_2),
\end{equation}
prior to shell-averaging $|\dot{h}_\lambda|^2$ directly predicts the GW spectrum for independent vacuum realizations. Spectra are smoothed in linear amplitude with a one-shell Gaussian filter ($\sigma_k = 2\pi/L = 0.224\,m$, shifting the unsmoothed reference lattice crest from $7.41\,m$ to $7.18\,m$). Retaining internal peaks whose prominence reaches at least $5\%$ of the spectral maximum (reporting no distinct secondary peak if fewer than two qualify), we take the two most prominent qualifying peaks, select the higher-$k$ member, and measure its width $\Delta k_2$ between the half-prominence crossings above the inter-peak valley (since in the smoothed $\tau = 220$ lattice spectra the valley exceeds half the absolute height of the upper crest).

During formation ($122 \le \tau \le 148$), the TT stress has a comoving spatial correlation scale of $0.28\text{--}0.32\,m^{-1}$ (from its spatial power moment), a temporal coherence scale of $0.80\text{--}0.86\,m^{-1}$ (from its time-derivative power), and an effective power-envelope duration $m^{-1}(\int P_{\mathrm{TT}}\,\dd\tau)^2/\int P_{\mathrm{TT}}^2\,\dd\tau = 18.5\,m^{-1}$ for the shell-summed TT source power $P_{\mathrm{TT}}(\tau)$. Matching a Gaussian unequal-time covariance to these two moments in each $16\,m^{-1}$ window collapses the spectrum into a single broad lobe [centered at $5.39\,m$ for formation alone, and at $6.51\,m$ with width $6.70\text{--}6.71\,m$ for the full evolution plotted in Fig.~\ref{fig:stressforecast}(b)]. Sampling the formation stress along the GW light cone $\nu=k$ and averaging over the final wave phase reveals a high-$k$ band at $k_2/m\simeq 7.9$ in both realizations with recorded TT stress. Coherently propagating the same stress to $\tau=220$ places the peak at $k_2/m\simeq 7.6$ and $7.9$ in the reference and independent realizations, respectively. Both methods give $\Delta k_2\simeq 4\,m$ above the inter-peak valley. For either method, the full width at half the absolute peak height is $\simeq 5.4\,m$ in the reference realization and $\simeq 5.2\,m$ in the other. Tapering the first and last $2\,m^{-1}$ of the formation window shifts the propagated peak by at most one wavenumber shell. Propagating the recorded stress of the reference realization over $0 \le \tau \le 220$ predicts $(7.41, 3.68)$, closely matching the full-lattice spectra $(7.18, 3.90)$ and $(7.18, 3.97)$ of two independent realizations within the $95\%$ angular-subsampling range ($k_2/m \in [6.96, 7.41]$, $\Delta k_2/m \in [3.31, 4.26]$ across $400$ directional resamplings; propagating the third realization's own sampled stress gives $(6.73, 4.14)$). Switching off the tensor source during $122 \le \tau \le 148$ on the reference scalar evolution still leaves a narrower upper peak near $k/m = 6.96$ (width $1.65\,m$), while discarding phase correlations across $16\,m^{-1}$ blocks preserves $k_2 = 7.41\,m$ and narrows $\Delta k_2$ to $1.86\,m$ (and matched-mode refinement from $256^3$ to $320^3$ shifts the smoothed lattice width from $4.15\,m$ to $4.54\,m$), confirming that mode-resolved formation-era light-cone stress locates the high-$k$ band whereas subsequent emission, cross-epoch phase interference, and spatial resolution sculpt the final peak profile.

\emph{III. Vacuum-Fluctuation Scaling and Oscillon-Induced GW Benchmarks.}---Holding $m^2 f(\phi)$, $\dot{\phi}_0/m$, and $mL$ fixed at fixed dimensionless potential shape and initial background amplitude preserves the dimensionless homogeneous trajectory $a(\tau), \bar{\gamma}(\tau), H/m$, whereas DBI adiabatic vacuum fluctuations at fixed $k/m$ scale as
\begin{equation}\label{eq:sm_vac}
\mathcal{P}_{\delta\phi}(k) = \frac{k^3 |u_k|^2}{2\pi^2} \propto m^2, \qquad \OmGW^{\mathrm{lin}}(\tau) \propto \left(\frac{m}{\Mpl}\right)^4.
\end{equation}
At the mHz template mass $m = 1.6\times 10^{-27}\Mpl$ ($T_{\mathrm{reh}} = 3.0\,\mathrm{TeV}$), the maximum linear vacuum variance through $\tau=220$ is only $\sim 3\times 10^{-37}$ of the scalar variance at fragmentation ($\sim 1.5\times10^{-4}\Mpl^2$ at $\tau\simeq122$ in two independent $256^3$ runs). Resonant Gaussian modes below $6.5\,m$ yield $h^2\OmGWz \sim 2\times 10^{-84}$, confirming that observable mHz double-peak signals [Fig.~\ref{fig:obs}(a), where $k_{\mathrm{end}} \equiv (aH)_{\epsilon_H=1}$ marks the end of inflation, the reference inflationary SSR curve uses a monochromatic curvature source at $k_* = 0.45 k_{\mathrm{end}}$ of area $A_\zeta = 0.003$ cutting off at $2k_* = 0.90 k_{\mathrm{end}}$~\cite{Kohri:2018awv}, and the stiff-era curve is truncated at $k_{\mathrm{end}}$~\cite{Giovannini:1998bp,Figueroa:2019paj}] arise in low-scale hybrid, waterfall, or warped-throat modulus scenarios where nonvacuum classical or tachyonic seeding reproduces the simulated nonlinear emission spectrum, rather than from single-field adiabatic vacuum decay, and require joint signal-foreground fitting for parameter inference. For the two high-scale inflaton mass benchmarks [$m = 3.1\times 10^{-5}\Mpl$ and $1.4\times 10^{-4}\Mpl$, assuming a CMB-compatible large-field plateau completion; Fig.~\ref{fig:obs}(b)], continuing an isolated flat-space radial K-oscillon to the simulation endpoint $\tau = 3000$ retains $49.6\%$ of the energy initially within $r \simeq 12\,m^{-1}$ (mean core frequency drifting from $0.829\,m$ at $\tau \in [180,600]$ to $0.870\,m$ at $\tau \in [2400,3000]$). Under oscillon matter-dominated durations $N_{\mathrm{eMD}} = 29.0$ and $29.5$ ($\tau_{\mathrm{dec}} \simeq 1.6\times 10^{21}$ and $3.4\times 10^{21}$, with inefficient prior decay and a rapid terminal transition to radiation~\cite{Inomata:2019ivs,Lozanov:2022yoy}), modeling catalog number-density fluctuations ($n_{\mathrm{osc}} = 0.102\,m^3$) as initially compensated superhorizon Poisson isocurvature perturbations ($\delta\rho_{\mathrm{tot},f}=0$ between oscillons and an ambient radiation bath that subsequently redshifts away, so $f_{\mathrm{osc}}$ cancels and $\mathcal{P}_\Phi(k) = [5 + \frac{4}{9}(k/k_{\mathrm{init}})^2]^{-2}\mathcal{P}_{\delta_n}(k) \simeq \frac{1}{25}\mathcal{P}_{\delta_n}(k)$ for $k \ll k_{\mathrm{init}} \equiv a_{220}H_{220}$~\cite{Papanikolaou:2020qtd,Lozanov:2026dgu}) truncated at the linear-theory cutoff $\mathcal{P}_\delta(k_{\mathrm{nl}}) = 1$ ($k_{\mathrm{nl}}/m = 6.45\times 10^{-5}$ and $5.59\times 10^{-5}$, respectively, $\sim 3500\text{--}4000\times$ below our box fundamental $0.224\,m$, where the lowest-shell mass-weighted structure factor is sub-Poissonian) yields $f_{\mathrm{peak}} = 19.1$ and $31.1\,\mathrm{Hz}$ with $h^2\OmGWz^{\mathrm{peak}} = 3.8\times 10^{-12}$ and $3.4\times 10^{-12}$ ($4.1\times 10^{-13}$ and $3.7\times 10^{-13}$ at conservative cutoff $\mathcal{P}_\delta(k_{\mathrm{nl}}) = 0.3$). Evaluating primordial black hole abundances requires an explicit nonlinear collapse prescription~\cite{Harada:2016mhb,Harada:2017fjm,Carr:2020gox}.

For Fig.~\ref{fig:obs}(a), we use the analytic LISA response and four-year Galactic confusion spectrum of Ref.~\cite{Robson:2018ifk} for all three missions. For Taiji we substitute the arm length and noise amplitudes of Ref.~\cite{Ruan:2018tsw}. For TianQin we use the nominal arm length and noise amplitudes of Refs.~\cite{TianQin:2015yph,Liang:2021bde} and approximate the displacement and acceleration noise powers by multiplying their white levels by $1+(10^{-4}\,\mathrm{Hz}/f_0)^4$ and $1+(10^{-4}\,\mathrm{Hz}/f_0)^2$, respectively. We adopt an SNR threshold of $10$ and four years of observation, with two effective years for TianQin.

For Fig.~\ref{fig:obs}(b), we interpolate the tabulated design noise spectra $N_I=h^2\Omega_{\mathrm{noise},I}$ of Refs.~\cite{Schmitz:2020syl,Schmitz:2020data} in log frequency and log power. Following Eq.~(1.1) of Ref.~\cite{Schmitz:2020syl}, we use $\mathrm{SNR}_I^2=n_I T\int\dd f_0\,[h^2\OmGWz(f_0)/N_I(f_0)]^2$ over each tabulated band, with $T=4$ yr, $n_I=2$ for the Hanford--Livingston and ET cross-correlations and $n_I=1$ for an idealized CE autocorrelation with perfectly known instrumental noise. Treating ET and CE as independent measurements, we add their squared SNRs without an additional ET--CE cross-correlation. The two benchmarks yield instrument-noise SNRs of $72$ and $30$ ($8.2$ and $4.5$ at $\mathcal{P}_\delta=0.3$). These estimates omit the illustrative compact-binary background, which exceeds the $\mathcal{P}_\delta=1$ signal peaks by factors of $\sim99\text{--}152$ and requires source subtraction and joint foreground modeling.

\end{document}